%% file: main_prl.tex
\documentclass[aps,prl,twocolumn,reprint,superscriptaddress,amsmath,amssymb]{revtex4-2}
\usepackage{graphicx,siunitx,xcolor,hyperref}
\hypersetup{colorlinks=true, linkcolor=blue!50!black, citecolor=blue!50!black, urlcolor=blue!50!black}

\begin{document}

\title{Electron Beam Shaping with Optically Addressed Photovoltaic Membranes}

\author{S. A. Koppell}
\affiliation{Department of Applied Physics, Stanford University, Stanford, California 94305, USA}
\author{Y. Israel}
\affiliation{School of Physics and Astronomy, Tel Aviv University, Tel Aviv 6139001, Israel}
\author{A. J. Bowman}
\affiliation{Salk Institute for Biological Studies, La Jolla, California 92037, USA}
\author{M. A. Kasevich}
\email{kasevich@stanford.edu}
\affiliation{Department of Physics, Stanford University, Stanford, California 94305, USA}

\begin{abstract}
We optically control a \SI{200}{keV} electron wavefront with a photovoltaic membrane, a Pt/Ti patch on a p-Si window. Light reversibly shifts the Fresnel fringes at the patch edge, sublinearly in power and with a sign that reverses through focus. The fringe distortion is consistent with a patch photovoltage of tens of millivolts, a few radians of phase for $\sim$\SI{10}{\micro W} on the patch. A larger uniform shift likely comes from surface photovoltage on bare Si. Modeling an optically addressed device, we find that under a microwatt of patterned light could correct the spherical aberration of a \SI{200}{kV} objective.
\end{abstract}

\maketitle

Programmable electron phase plates could enable dose-efficient phase contrast and adaptive optics \cite{Okamoto2010}, simplify aberration correction, and enable new measurements, as spatial light modulators have for light \cite{Maurer2011}. Thin-film Zernike \cite{Danev2001}, Boersch \cite{Schultheiss2006}, hole-free \cite{Malac2012} and Volta \cite{Volta2014} phase plates, Einzel lens arrays \cite{verbeeck2018,Yu2023} and ponderomotive phase plates \cite{schwartz2019,Turnbaugh2021,Mihaila2022,Mihaila2025corrector,Petrov2026} shape electron wavefronts, but suffer from charging and phase drift, low transmission, or large laser power requirements. No scalable, programmable phase shaper for TEM has yet been demonstrated.

Here we shape the electron phase with a thin-film photodiode. Light changes the potential at the surface of a metal--semiconductor (Schottky) junction, and the electrostatic field this creates outside the membrane shifts the phase of electrons passing nearby. The phase pattern can be set either by patterning the junction or by patterning the illumination. Because the photodiode mediates the interaction between light and electrons, microwatts of light suffice, several orders of magnitude less laser power than ponderomotive phase plates require, and the number of addressable pixels is limited mainly by the resolution of the projected light pattern and by lateral conduction in the film. Our proof-of-concept device demonstrates both routes in one experiment. A lithographically patterned junction produces a photovoltage, and a larger deflection most likely arises from the photovoltage of the surrounding unpatterned Si, which follows the light distribution. We then design an optically programmed aberration corrector with an unpatterned junction.

\begin{figure*}[t]
\includegraphics[width=\textwidth]{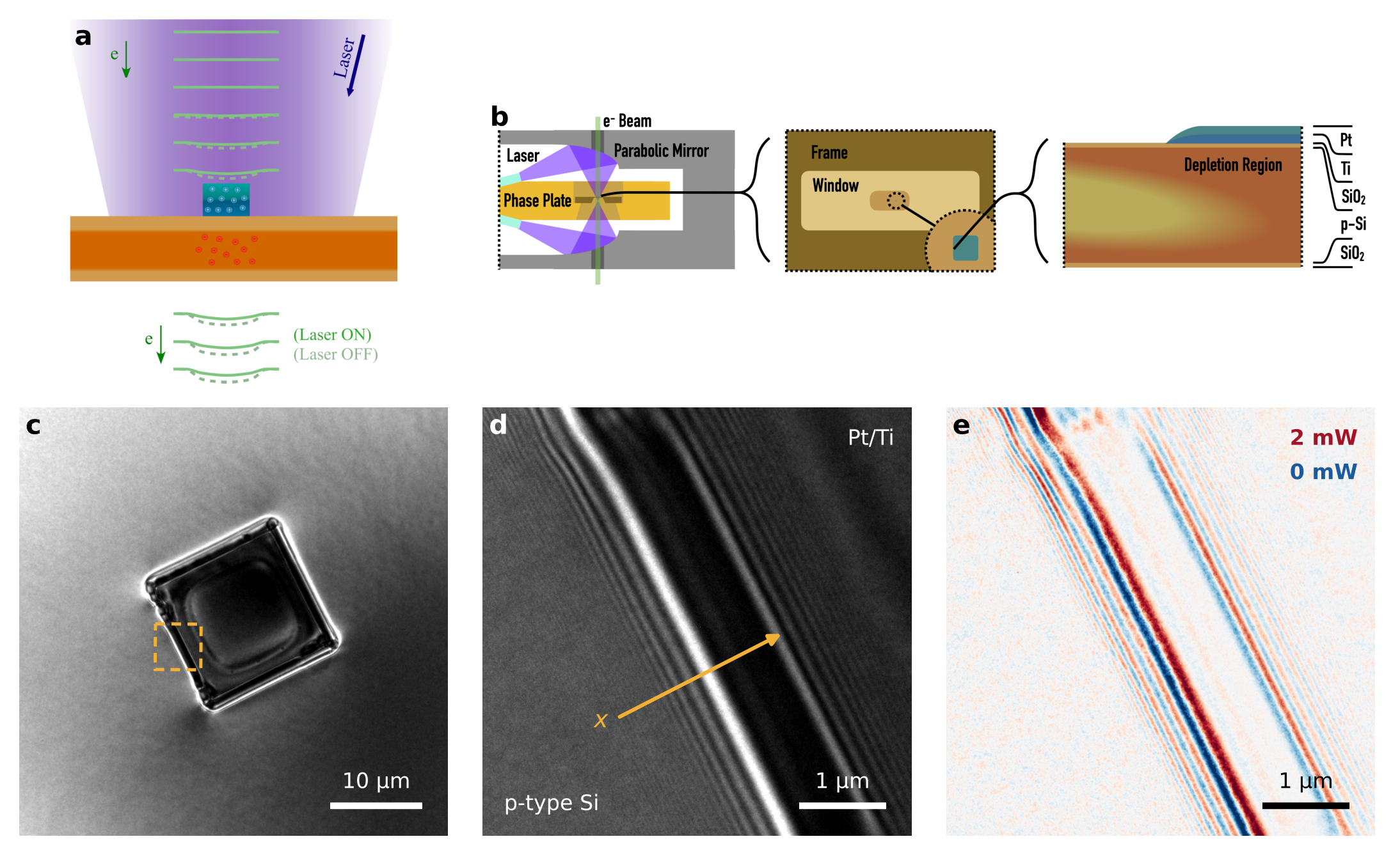}
\caption{Device and measurement. (a)~Electrons crossing a metal patch on a Schottky photodiode acquire a phase set by the patch's surface potential, which illumination changes (solid vs dashed wavefronts). The $+$ and $-$ symbols mark the junction charge in the dark, which illumination reduces. (b)~The phase plate sits at the focus of the parabolic mirror of a cathodoluminescence holder, which delivers light from an optical fiber. (c)~Low-magnification image of the Pt/Ti patch. The dashed box marks the field of view of (d) and (e). (d)~Defocused image of one patch edge, laser off. The arrow marks the edge-normal axis $x$. (e)~Difference of the \SI{2}{mW} and laser-off images. The fringes shift nearly rigidly toward the metal.}
\label{fig:device}
\end{figure*}

\textit{Device and measurement}.---The device (Fig.~\ref{fig:device}), supplied by Norcada (Edmonton, Canada), is a \SI{65}{nm} single-crystal, boron-doped Si(100) membrane ($N_a\approx\SI{3e17}{cm^{-3}}$) with its native oxide, carrying a square patch of \SI{5}{nm} Pt on \SI{5}{nm} Ti that forms the Schottky junction. The patch is \SI{16.5}{\um} across, which sets the length scale of all images (End Matter). The device was mounted at the focus of a cathodoluminescence holder in an FEI Tecnai G2 F20 at \SI{200}{kV}. The holder's fiber, run in reverse, illuminates the membrane with \SI{405}{nm} light in a spot quoted as about \SI{200}{\um} across. We report the laser power $P$ at the fiber input. For a Gaussian spot centered on the window, about \SI{0.5}{\percent} of $P$ falls on the patch, which sits \SI{73}{\um} from the window center.

\begin{figure}[t]
\includegraphics[width=\columnwidth]{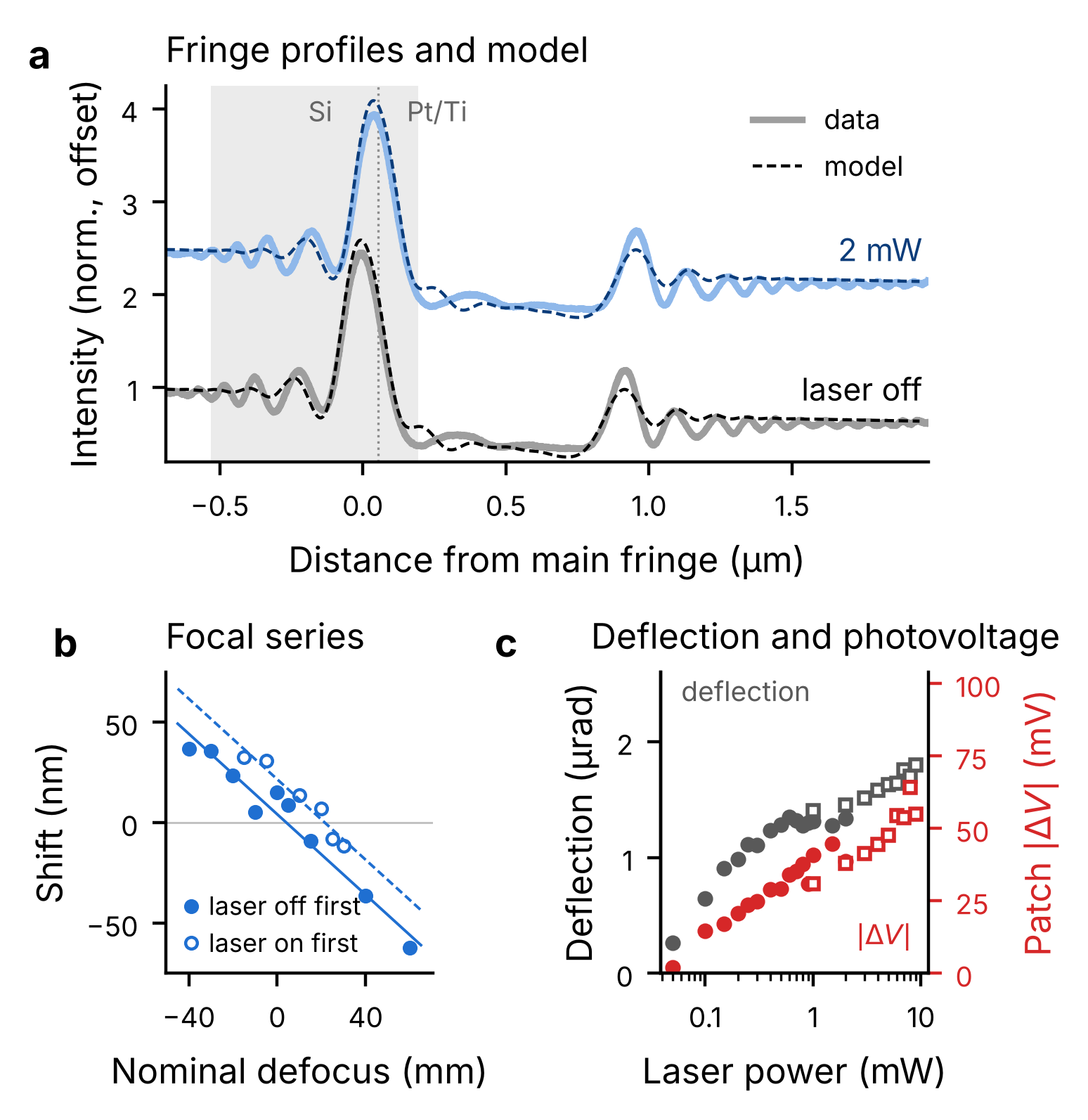}
\caption{Laser-induced fringe shift. (a)~Profiles with the laser off and at \SI{2}{mW} (offset by 1.5), normalized to the laser-off level on the Si side, with the model (dashed) for $V_0=\SI{-0.5}{V}$. The \SI{2}{mW} model differs from the laser-off model in the patch potential and a uniform deflection. The dotted line marks the fitted metal edge and the shaded band the window used to measure shifts. (b)~Shift at \SI{10}{mW} versus nominal defocus, for pairs with the laser-off (filled) or laser-on (open) frame recorded first, with one slope and an offset between the two orders. (c)~Uniform deflection and patch photovoltage for $V_0=\SI{-0.5}{V}$ after drift correction, for the low-power (filled) and high-power (open) series.}
\label{fig:profiles}
\end{figure}

The low-spatial-frequency phase of the photovoltage is invisible in focus, so we imaged one patch edge at large defocus in low-magnification mode, where the edge produces a strong set of Fresnel fringes (Fig.~\ref{fig:device}d). Switching on the laser displaces the whole fringe system toward the metal (Fig.~\ref{fig:device}e). We recorded two power series, 15 powers from \SIrange{0.05}{2}{mW} and \SIrange{1}{9}{mW} in \SI{1}{mW} steps, with laser-off frames before and after each, and laser-on/off pairs at 15 settings of the defocus control with \SI{10}{mW}. Binning pixels by their distance from the tilted edge yields profiles supersampled at a quarter pixel (Fig.~\ref{fig:profiles}a). We measure the displacement of the fringe system by a least-squares fit of the shifted laser-off profile to each laser-on profile, with statistical errors below \SI{0.7}{nm}.

\textit{Model}.---In steady state the junction current balances the photocurrent $I_\gamma\propto P$, so for a junction whose current depends exponentially on bias the photovoltage is
\begin{equation}
\Delta V = n\frac{k_BT}{q}\ln\!\left(1+\frac{I_\gamma}{I_0}\right)\equiv A_V\ln\!\left(1+\frac{P}{P_0}\right),
\label{eq:Voc}
\end{equation}
with ideality factor $n$ and background current $I_0$. It cannot exceed the band bending of the junction. The same physics applies to the depleted native-oxide surface of the bare Si around the patch, so light produces a surface photovoltage of the same sign there too. A surface potential $V_s(\vec r)$ on the patch, relative to the surrounding surface, creates an electrostatic field outside the membrane, and integrating along the beam yields the phase
\begin{equation}
\phi(\vec r)=\frac{\sigma}{2\pi}\!\int\! d^2r'\,\frac{V_s(\vec r')}{|\vec r-\vec r'|}=\sigma\,\mathcal F^{-1}\!\left\{\frac{\tilde V_s(\vec k)}{|\vec k|}\right\},
\label{eq:phase}
\end{equation}
where $\tilde V_s$ is the two-dimensional Fourier transform of $V_s$, $|\vec k|$ the angular spatial frequency and $\sigma=\SI{7.29}{rad\,V^{-1}\,\um^{-1}}$ at \SI{200}{kV}. For the \SI{16.5}{\um} patch, \SI{1}{V} shifts the phase at its center by \SI{67.5}{rad}. Here we take the field to act only in the vacuum above the patch, screened below by undepleted p-Si (zero-bias depletion width \SIrange{46}{54}{nm} \cite{Cetin2005}).

We model the image along the normal $x$ through the midpoint of one patch edge. The exit wave $\psi=T_m^{t(x)/2}e^{i\phi(x)}$ carries the phase of Eq.~\eqref{eq:phase} for a uniform patch potential, plus the inner-potential phase $\phi_0\,t(x)$ of the metal film, with $T_m$ and $\phi_0$ the transmission and phase of the film interior. The relative thickness $t(x)$ rises linearly from the edge over a width $w_t$ and carries a rim of excess thickness $h$ within $w_r$ of the edge, as seen in Fig.~\ref{fig:device}c. Illumination around the patch can also deflect the beam as a whole, which we include as a uniform phase ramp $2\pi\Delta\theta\,x/\lambda$ that translates the defocused image by $\Delta f\,\Delta\theta$. We propagate $\psi$ to defocus $\Delta f$ ($\lambda=\SI{2.51}{pm}$) and include partial coherence and detector blur as a Gaussian blur. A two-dimensional simulation of the square patch confirms this one-dimensional model (End Matter).

\textit{Power dependence}.---The fringe shift (Table~\ref{tab:results}) is strongly sublinear in power but not logarithmic. The two sweeps agree at their common powers to within \SI{0.4}{nm}. The local slope is \SI{30(2)}{nm} per decade between \SIlist{0.1;0.5}{mW}, nearly flat between \SIlist{0.5;2}{mW} and \SI{17.2(12)}{nm} per decade between \SIlist{1;9}{mW}, which no single law of the form of Eq.~\eqref{eq:Voc} can produce. The sum of a component that saturates near \SI{0.2}{mW} ($\SI{38}{nm}\times\tanh(P/\SI{0.23}{mW})$) and a nearly linear one, reaching \SI{20}{nm} at \SI{9}{mW}, describes both sweeps to \SI{1.0}{nm} r.m.s.\ (End Matter). Two photoactive regions with different saturation, such as the patch and the surrounding Si, would produce such a response. Laser heating, \SIrange{20}{50}{K} at the patch at \SI{9}{mW} but less than \SI{3}{K} below \SI{0.5}{mW}, could contribute to the linear component, so the data below about \SI{1}{mW} provide the measure of the photovoltaic response least affected by heating.

\textit{Focal series}.---The shift reverses sign through focus (Fig.~\ref{fig:profiles}b), so it is a change of electron deflection, not specimen motion. Its direction, toward the metal at underfocus, means that the light lowers the surface potential, as expected for p-Si, where photogenerated electrons are driven toward the surface and into the metal. In the six pairs where the laser-on frame was recorded first, the shift is more positive by a constant \SI{17(3)}{nm}. A constant offset is a specimen displacement, not a residual deflection, which would change sign through focus. It does not grow with the \SIrange{21}{51}{s} between the frames of a pair, so it is not steady drift, and its origin remains unclear (End Matter). With this offset, all 15 pairs follow one slope of \SI{-1.00(6)}{nm} per nominal millimeter (residual \SI{6}{nm} r.m.s.), and the line midway between the two orders crosses zero at a nominal \SI{+13}{mm}. The defocus control is not calibrated, but fitting the dark model to the laser-off frame of each pair provides its true defocus (End Matter). The fitted defocus values and order-corrected shifts yield a deflection of \SI{1.6(1)}{\micro rad} at \SI{10}{mW}, close to the \SI{1.8}{\micro rad} of the power series at \SI{9}{mW}.

\textit{Patch photovoltage and uniform deflection}.---A change of the patch potential alone would deflect electrons most strongly near the edge, where its phase gradient is concentrated, and would move the fringes inside the metal less than the main fringe. Instead, the shift at \SI{2}{mW}, measured in sliding windows across the field of view, falls only from \SI{44}{nm} at the main fringe to \SI{38}{nm} \SI{1.4}{\um} inside the metal, and the fringes on the Si side move as far as the main fringe. Fitting the \SI{2}{mW} profile with the patch potential alone requires $\Delta V\approx\SI{-0.45}{V}$ and predicts a shift that falls to \SI{12}{nm} inside the metal (End Matter). Most of the shift is therefore a deflection that is uniform over the \SI{3}{\um} field of view.

To separate the two effects, we fix the dark patch potential $V_0$ between \SIlist{-0.3;-0.8}{V}, the range expected for the Pt/p-Si contact potential difference, and fit the remaining model parameters (End Matter) to the laser-off profile. Every fit reproduces the fringe pattern with residuals of \SIrange{6.8}{7.7}{\percent} of the background intensity (Fig.~\ref{fig:profiles}a), with $\Delta f=\SIrange{-25.8}{-26.2}{mm}$. The fitted $\phi_0$ (\SIrange{5.8}{7.0}{rad}) exceeds the \SI{1.8}{rad} of the nominal film, so it is an effective phase that also absorbs unresolved structure at the edge, where optical images show a folded rim. Potentials of the reversed sign, which we exclude on physical grounds, fit slightly better (\SIrange{5.7}{6.0}{\percent} for $V_0=+0.3$ and $+0.6$~V), so the fringe pattern alone does not fix the sign of $V_0$. We then fit each laser-on profile with two physical parameters, the change $\Delta V$ of the patch potential and the uniform deflection $\Delta\theta$. This reproduces every laser-on profile as well as the laser-off profile and the local shifts across the field of view, whereas $\Delta V$ alone leaves residuals of up to \SI{10}{\percent}. Laser-off frames before and after each sweep show a slow drift of the dark state, linear in time, which we subtract (End Matter). Neighboring frames then scatter by \SI{3}{mV} in $\Delta V$ and \SI{0.04}{\micro rad} in $\Delta\theta$.

Table~\ref{tab:results} lists the uniform deflection and the patch photovoltage. The deflection hardly depends on $V_0$ and corresponds to a phase gradient of \SI{3.5}{rad\per\um} at \SI{2}{mW}. Because the fringe shift equals $\Delta f\,\Delta\theta$, these values scale inversely with the fitted defocus, and the microscope's defocus calibration may not be accurate at such large values. Both quantities contain the saturating and the linear components of the total shift, so the parameters of the individual junctions cannot be extracted. In this picture, about \SI{10}{\micro W} on the patch changes the phase at its center by a few radians. The edge fringes record the phase gradient rather than the total phase, but differential off-axis holography of a similar Pt/Ti/p-Si junction at \SI{300}{kV} finds a light-induced phase change of \SIrange{1.9}{2.6}{rad} at the center of the contact \cite{Schaap2026}, of the same order.

\begin{table}[b]
\caption{Fringe shift, uniform deflection $\Delta\theta$, patch photovoltage $|\Delta V|$ and phase change $\phi_c$ at the patch center [Eq.~\eqref{eq:phase}], after drift correction. Ranges span the fits for $V_0=\SIrange{-0.3}{-0.8}{V}$.}
\label{tab:results}
\begin{ruledtabular}
\begin{tabular}{lcccc}
$P$ (mW) & Shift (nm) & $\Delta\theta$ (\si{\micro rad}) & $|\Delta V|$ (mV) & $\phi_c$ (rad)\\\hline
0.1 & 16.5 & 0.64--0.65 & 14--15 & 0.96--1.00\\
2 & 43.7 & 1.39--1.40 & 38--39 & 2.58--2.62\\
9 & 58 & 1.77--1.81 & 54--57 & 3.63--3.85\\
\end{tabular}
\end{ruledtabular}
\end{table}

\textit{Origin of the uniform deflection}.---A deflection uniform over the field of view requires a potential that varies over tens of micrometers or more. The most plausible source is the surface photovoltage of the bare Si, which follows the illumination on both faces of the membrane. For a Gaussian spot of \SIrange{30}{80}{\um} standard deviation centered \SIrange{60}{90}{\um} from the patch, a local photovoltage following Eq.~\eqref{eq:Voc} reproduces the overall rise of $\Delta\theta$, though not its sharp saturation near \SI{0.2}{mW}, but requires \SIrange{0.46}{1.07}{V} at the spot center at \SI{2}{mW}. A photovoltage capped near the band bending ($\leq\SI{0.8}{V}$) reaches the observed deflection only if the spot is centered \SIrange{120}{280}{\um} from the patch, in the far half of the $\SI{150}{\um}\times\SI{300}{\um}$ window or beyond it. The bare-Si photovoltage is therefore probably a major contributor, but charging of the frame or holder cannot be excluded. In both cases, unpatterned, illuminated surfaces produce an optically induced phase gradient of several \si{rad\per\um}. The patch, a patterned junction, adds a phase feature defined by lithography, while around it the light distribution on an unpatterned junction sets a phase gradient.

\begin{figure}[t]
\includegraphics[width=0.85\columnwidth]{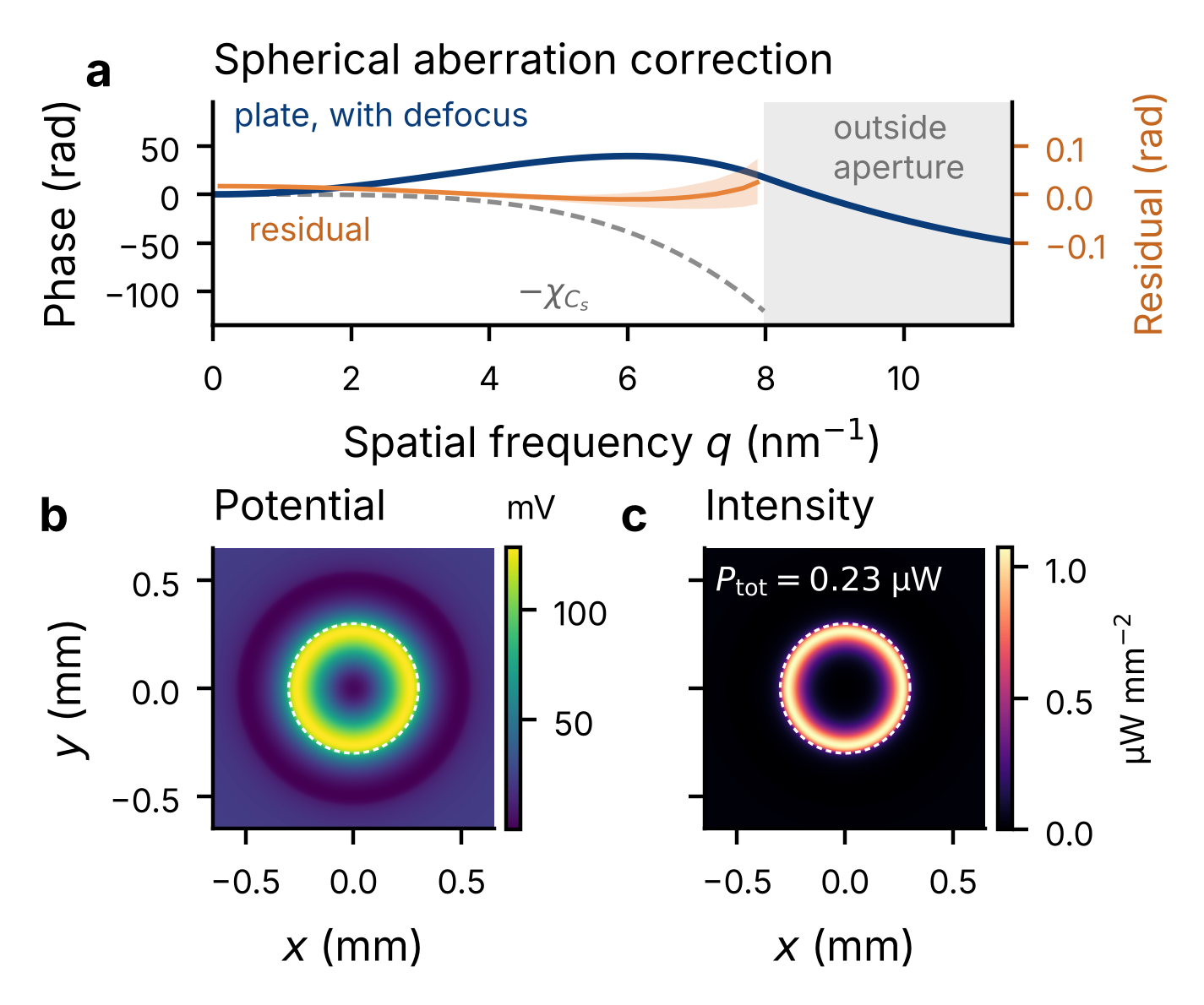}
\caption{Proposed optically programmed spherical-aberration corrector (model). (a)~Phase cancelling $C_s=\SI{1.2}{mm}$ at \SI{200}{kV} (dashed) and the programmed phase, with \SI{-275}{nm} defocus and a smooth roll-off outside the \SI{20}{mrad} aperture (solid), with the residual error after refocusing (orange, right axis). (b)~Required surface potential in the central region of a \SI{2}{mm} plate (the dashed line marks the aperture edge). (c)~Required \SI{405}{nm} intensity for a junction limited by thermionic emission. $P_\text{tot}$ is the total power.}
\label{fig:cs}
\end{figure}

\textit{Optically programmed phase plates}.---The patch provides a sharp feature to demonstrate the physics, but its phase pattern is fixed by lithography. A plate with an unpatterned junction would instead allow the light distribution to set the photovoltage pattern. By Eq.~\eqref{eq:phase}, a phase feature of size $d$ requires a potential of order $\phi/(\sigma d)$, so a millimeter-scale membrane can impose hundreds of radians with photovoltages of $\sim\SI{0.1}{V}$. Smooth, large-scale phase patterns such as aberration corrections are therefore well matched to the logarithmic, sub-volt response of a photodiode. Spherical aberration has been corrected with a sculpted thin film \cite{Shiloh2018}, and corrections with optical fields have been proposed and demonstrated \cite{Konecna2020,Mihaila2025,Mihaila2025corrector}. An optically programmed photovoltaic plate would combine the low drive power of the first with the reconfigurability of the second.

In our model of such a plate (End Matter), a continuous metal film is the common electrode, and a fully depleted, low-mobility p-type a-Si:H layer carries the photovoltage, set locally by the diode law and smoothed by sheet conduction. Inverting Eq.~\eqref{eq:phase} yields the surface potential for a target phase, from which the photocurrent and light intensity follow directly. Figure~\ref{fig:cs} shows a corrector for the spherical aberration of a \SI{200}{kV} objective ($C_s=\SI{1.2}{mm}$) out to \SI{20}{mrad}, placed in the probe-forming aperture plane, where the beam fills the aperture, with an effective focal length of \SI{15}{mm}. Balancing $C_s$ with \SI{-275}{nm} of defocus, which the objective compensates, and rolling the phase off smoothly outside the aperture keep the required potential below \SI{0.13}{V}, with a residual phase error of \SI{0.02}{rad} r.m.s.\ after refocusing. For a junction limited by thermionic emission over its \SI{0.76}{eV} barrier ($J_0=\SI{2.9e-15}{A\per\um\squared}$) and the measured hole mobility of p-type a-Si:H~\cite{Moore1977}, sheet conduction is negligible and the required power is \SI{0.23}{\micro W}. The power scales with $J_0$, so a junction with $J_0$ $10^3$ times larger would require \SI{0.23}{mW}. Changing the light pattern would reprogram the same plate for defocus, astigmatism or higher-order aberrations.

\textit{Discussion}.---A free-standing Schottky photodiode converts microwatts of light into a reversible change in the electron wavefront. Two effects were observed: a large-scale deflection that we attribute to non-uniform illumination of the p-Si window, and a local deflection due to tens of millivolts of photovoltage on the metal patch. These two contributions correspond to two schemes for shaping the electron phase, using either a patterned junction or patterned light. Because a phase feature of size $d$ requires only $\sim\phi/(\sigma d)$ of potential, large, smooth patterns such as aberration corrections are favored. A semiconductor layer at the threshold of full depletion and a lower background current would increase the phase change per unit power, a weakly scattering electrode such as graphene would increase transmission, and patterned illumination projected into the column would make the plate programmable. Where the beam fills the aperture, as in Fig.~\ref{fig:cs}, the dose rate is about seven orders of magnitude below that of a beam focused to \SI{100}{nm}, and slow changes of the junction could be compensated by recalibrating the light pattern. Beam-generated carriers, heating, contamination and the unmeasured response time require further study. The same light-induced potentials also make illumination a contrast mechanism for imaging device function, as differential holography of such junctions shows \cite{Schaap2026}. If these challenges are met, photovoltaic plates could provide adaptive aberration correction and switchable vortex, Airy and Bessel beams~\cite{Uchida2010,Verbeeck2010,Voloch-Bloch2013,Grillo2016}, bringing to electron microscopy some of the flexibility that spatial light modulators brought to light microscopy~\cite{Maurer2011}.

\begin{acknowledgments}
We thank D. Angell for technical assistance and J. Dionne for use of the Vulcan holder. This work was supported by the Gordon and Betty Moore Foundation (Grant No. 11475).
\end{acknowledgments}

\bibliography{references}

\input{endmatter}

\end{document}

%% file: endmatter.tex
\clearpage
\section*{End Matter}

\textit{Data and profiles}.---Micrographs were recorded with an Orius SC200 camera and a Vulcan cathodoluminescence holder, with \SI{1}{s} exposures. The low- and high-power series took \SI{3.4}{min} and \SI{2.2}{min}, with frames \SIrange{9}{23}{s} apart. Laser powers are the setting of the \SI{405}{nm} fiber laser and were not independently calibrated. The pixel calibration of the low-magnification images yields a patch side of \SI{23.8}{\um}. We rescale all lengths by $16.5/23.8=0.69$ so that the patch matches the \SI{16.5}{\um} side measured by optical microscopy (Norcada), corresponding to \SI{4.82}{nm} per pixel. Shifts, deflections and the fitted defocus scale with this factor. The edge direction, from the image structure tensor of the first laser-off frame, was kept fixed within each series (\ang{27} to the pixel grid). Pixels in rows 350--1000 were binned by their edge-normal coordinate in quarter-pixel bins. Shifts come from least-squares fits of $a\,I_\text{off}(x-s)+b$ from \SI{0.53}{\um} on the Si side to \SI{0.19}{\um} on the metal side of the main fringe (\SI{0.72}{\um} and \SI{0.96}{\um} of the steepest gradient for the focal series, with the edge direction of each laser-off frame). Errors are standard errors over five 130-row blocks. A Gaussian spot of \SI{50}{\um} standard deviation (the quoted \SI{200}{\um} as $1/e^2$ diameter), centered on the window, with \SI{10}{\percent} coupling loss, puts \SI{0.53}{\percent} of $P$ on the patch (\SI{0.37}{\percent} if \SI{200}{\um} is the full width at half maximum).

\textit{Model fits}.---The model parameters are $\Delta f$, $\phi_0$ (up to \SI{40}{rad}), $T_m$, $w_t$, $h$, $w_r$, the blur, the edge position, and an intensity scale and linear tilt, fitted to the first laser-off frame from \SI{2.15}{\um} on the Si side to \SI{1.95}{\um} on the metal side of the main fringe, from 18 starting points for each fixed $V_0$. The profile admits two solutions with similar residuals (Table~\ref{tab:dark}), near $\Delta f=\SI{-26}{mm}$ and near \SI{-38}{mm}, which we fitted separately with the defocus bounded to each. We quote the first, which the focal series supports (below). The second has a thinner, narrower rim and larger $\phi_0$, and gives deflections a third smaller and $|\Delta V|=\SIrange{29}{31}{mV}$ at \SI{2}{mW}. The thick-rim alternative, with the nominal $\phi_0=\SI{1.8}{rad}$ and a rim up to four times the film thickness, fits with \SI{12}{\percent} residuals, too poorly for its laser-on fits to give a stable $\Delta V$. Each power-series frame was then fitted with $\Delta V$, $\Delta\theta$, scale and tilt, all else held, against the first laser-off frame. To check the one-dimensional model, we propagated the exit wave of a $\SI{16}{\um}\times\SI{12}{\um}$ region around the edge midpoint on a \SI{4}{nm} grid with the exact phase of the square patch and averaged over the rows used. The result reproduces the one-dimensional profile to \SI{0.05}{\percent} r.m.s.\ and the main-fringe shifts for $\Delta V$ and $\Delta\theta$ to \SI{0.05}{\percent}.

\begin{table}[b]
\caption{Laser-off fits for the quoted solution (near), the second solution (far) and a potential of reversed sign (rev.), with lengths in calibrated units.}
\label{tab:dark}
\begin{ruledtabular}
\begin{tabular}{lcccccc}
& \multicolumn{3}{c}{near} & far & rev. \\
$V_0$ (V) & $-0.3$ & $-0.5$ & $-0.8$ & $-0.5$ & $+0.3$\\\hline
$\Delta f$ (mm) & $-25.8$ & $-26.0$ & $-26.2$ & $-38.4$ & $-25.7$\\
$\phi_0$ (rad) & 5.78 & 6.35 & 7.01 & 9.00 & 4.77\\
$T_m$ & 0.76 & 0.77 & 0.76 & 0.81 & 0.82\\
$w_t$ (\si{\um}) & 0.47 & 0.47 & 0.48 & 0.48 & 0.43\\
$h$ & 0.77 & 0.70 & 0.63 & 0.31 & 0.94\\
$w_r$ (\si{\um}) & 0.57 & 0.57 & 0.59 & 0.33 & 0.53\\
blur (nm) & 29 & 35 & 40 & 43 & 26\\
residual (\%) & 6.8 & 7.1 & 7.7 & 7.1 & 6.0\\
\end{tabular}
\end{ruledtabular}
\end{table}

\textit{Drift and scatter}.---The four laser-off frames, spanning \SI{10}{min}, yield $\Delta V$ and $\Delta\theta$ linear in time to within \SI{1.9}{mV} and \SI{0.18}{\micro rad}, at \SI{-3.6}{mV\per min} and \SI{-0.06}{\micro rad\per min}, the latter \SI{1.6}{nm\per min} of image motion. We subtract this line. It reduces the difference between the sweeps at their common powers from up to \SI{20}{mV} (each sweep referenced to its own first frame) to \SI{11}{mV} at \SI{1}{mW} and \SI{3}{mV} at \SI{2}{mW}. Second differences between neighboring frames provide the scatter quoted in the text, with anticorrelated errors in $\Delta V$ and $\Delta\theta$ (correlation $-0.3$ to $-0.4$), because both shift the main fringe.

\textit{Focal series}.---The pairs were recorded in the half hour before the power series, \SIrange{21}{51}{s} apart. Fitted separately, the nine pairs with the laser-off frame first and the six with the laser-on frame first have slopes of \SI{-1.00(8)}{} and \SI{-1.03(12)}{nm\per mm}, so the order adds a constant. A single line through all pairs leaves \SI{10}{nm} r.m.s., and the constant offset \SI{5.7}{nm}. An offset proportional to the time between the two frames of each pair, as steady drift would produce, fits worse (\SI{7.1}{nm} r.m.s., $\Delta\text{AIC}=6$). The gaps between pairs (\SIrange{30}{90}{s}) are only about twice as long as the pairs themselves, and the laser state between pairs was not recorded. We fitted each laser-off frame with the quoted dark model at $V_0=\SI{-0.5}{V}$, sample parameters fixed and only defocus, magnification, edge position and blur free. The frames from nominal \SIrange{-40}{+5}{mm} are reproduced with \SIrange{5.8}{8.5}{\percent} residuals. Their fitted defocus runs from \SIrange{-25.8}{-8.4}{mm}, changing by \SI{0.53}{mm} per nominal millimeter between \SIlist{-20;+5}{mm} and little below, and the magnification rises by \SI{46}{\percent}. The fit to the power-series frame yields \SI{-25.3}{mm}. A fit of the order-corrected shifts of these eight pairs, proportional to the fitted defocus, yields \SI{1.60(11)}{\micro rad} (residual \SI{6}{nm} r.m.s.). Frames near and beyond focus are not reproduced by any dark model. With the second solution of the laser-off fit instead, the fitted defocus moves away from focus, from \SIrange{-38}{-45}{mm}, as the control goes from nominal \SIrange{-30}{-10}{mm}, and the blur grows to \SI{180}{nm}, so we reject it.

\textit{Power dependence}.---For the shift of both series together (24 frames, \SI{1.5}{nm} per-frame error from the laser-off frames after each series), with $L(P)=A\ln(1+P/P_0)$ and $C(P)=S\tanh[B\ln(1+P/P_0)]$, the model $C+L$ has $\chi^2/\text{dof}=0.55$. The alternatives $C+C$, $L+L$, $C$ and $L$ have $\Delta\text{AIC}=1.8$, 44, 56 and 102. The saturating part behaves as \SI{38}{nm}$\times\tanh(P/\SI{0.23}{mW})$, and the second has $P_0\approx\SIrange{5}{7}{mW}$, so it is nearly linear. Both components appear in both $\Delta\theta$ and $\Delta V$.

\begin{figure}[t]
\includegraphics[width=\columnwidth]{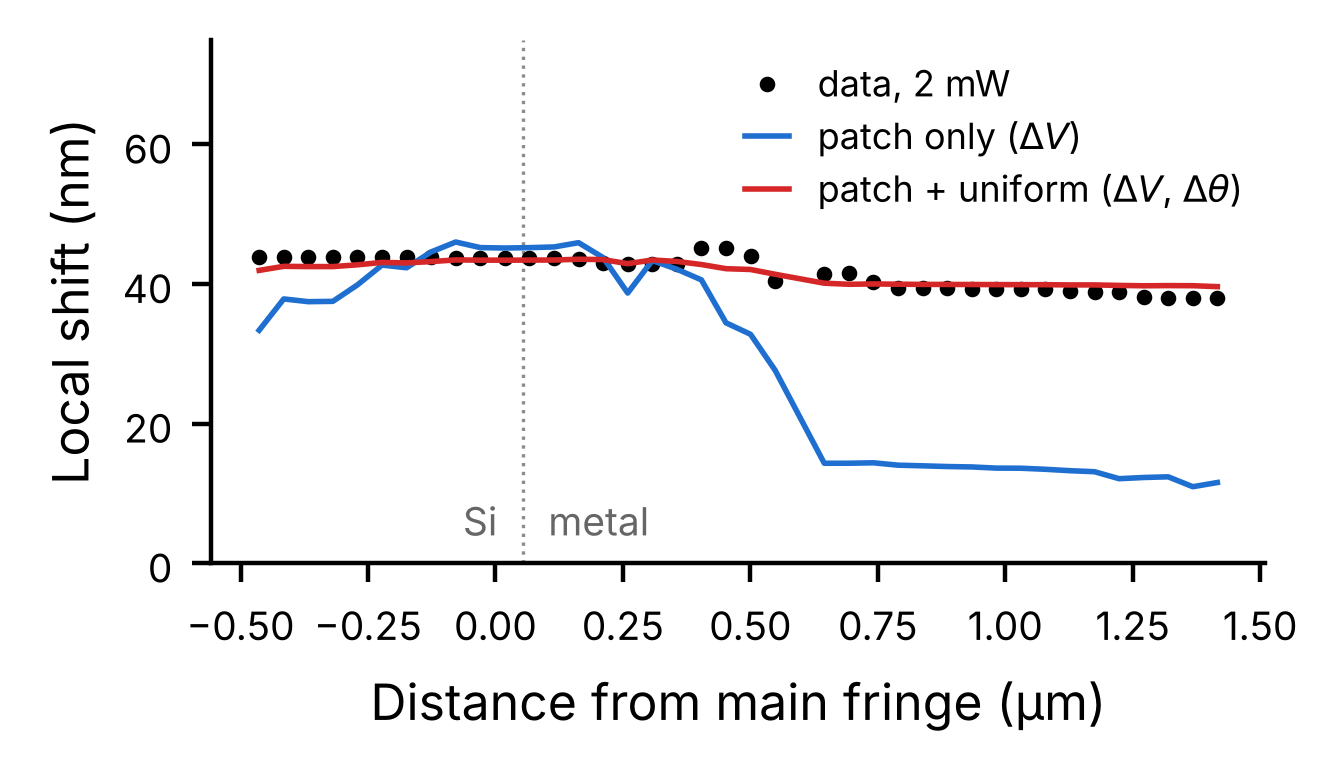}
\caption{Shift at \SI{2}{mW} in sliding windows across the field of view (points) and from model profiles in which the laser changes only the patch potential (blue, $\Delta V=\SI{-0.45}{V}$) or also adds a uniform deflection (red).}
\label{fig:local}
\end{figure}

\textit{Spatial structure}.---Figure~\ref{fig:local} shows the local shift at \SI{2}{mW}, measured with the shift fit in 80-pixel windows stepped by 10 pixels (windows with more than 10 counts r.m.s.\ contrast), with model curves evaluated in the same windows.

\textit{Bare-Si photovoltage}.---We model it as $V_s=A_s\ln[1+I(\vec r)/I_s]$ on both faces, with $I(\vec r)$ the Gaussian spot, and compute the deflection at the patch from Eq.~\eqref{eq:phase} by FFT on a \SI{1.6}{mm} grid. Fitting $A_s$ and $I_s$ to $\Delta\theta$ reproduces it to \SIrange{0.093}{0.099}{\micro rad} r.m.s.\ for spot radii of \SIrange{30}{80}{\um} and distances of \SIrange{60}{90}{\um}, more than twice the frame scatter, with $A_s=\SIrange{60}{240}{mV}$ per $e$-fold. A uniform photovoltage over the back surface of the window alone produces only \SI{0.5}{\micro rad\per V} at the patch.

\textit{Heating}.---From in-plane conduction to the frame (thin-film conductivity \SIrange{40}{100}{W\,m^{-1}K^{-1}}, \SI{29}{\percent} absorption \cite{byrnes2019}) and radiation, the patch warms by \SIrange{4}{11}{K} at \SI{2}{mW} and \SIrange{20}{50}{K} at \SI{9}{mW}. This lowers junction photovoltages by \SIrange{12}{30}{mV} and \SIrange{55}{135}{mV} ($\approx\SI{2.7}{mV\per K}$), and thermal expansion moves the patch by \SIrange{2}{5}{nm} at \SI{9}{mW}, equivalent to \SIrange{0.1}{0.2}{\micro rad} at fixed defocus. Thermoelectric potentials deflect the beam by at most \SI{0.1}{\micro rad}.

\textit{Corrector model}.---The model device is Pt \SI{5}{nm} / Ti \SI{5}{nm} / SiO$_2$ \SI{2}{nm} / p-type a-Si:H \SI{38}{nm} / SiO$_2$ \SI{2}{nm}, with the metal held at the frame potential. A neutral region would conduct laterally and blur the pattern, so the layer must stay fully depleted, $t_s\le W$. Heavy doping thins the depletion layer but allows holes to tunnel through the barrier, so we take an effective space-charge density of \SI{5e17}{cm^{-3}} ($k_BT/E_{00}=4.7$, $W=\SI{38}{nm}$ at the largest photovoltage of the design). For a barrier of \SI{0.76}{eV} with $n=1.25$ \cite{Cetin2005}, we take the thermionic value $J_0=A^*T^2e^{-q\Phi_B/k_BT}=\SI{2.9e-15}{A\per\um\squared}$ ($A^*=\SI{32}{A\,cm^{-2}K^{-2}}$, $T=\SI{295}{K}$) and $\mu_p=\SI{5.5e-4}{cm^2\,V^{-1}s^{-1}}$ \cite{Moore1977}. Forward bias $V$ adds a hole charge $\epsilon_sV/t_s$, so the photocurrent density is
\begin{equation}
J_\gamma=J_0\left(e^{V/nv_t}-1\right)-\frac{\epsilon_s\mu_p}{t_s}\nabla\cdot(V\nabla V),
\end{equation}
explicit in the target $V$, from $V=\sigma^{-1}\mathcal F^{-1}\{|\vec k|\tilde\phi\}$ on a $1024^2$ grid over a \SI{2}{mm} membrane, with a uniform offset so that $V\geq0$ and $J_\gamma\geq0$. The light intensity follows from an absorbed fraction of 0.46 at \SI{405}{nm} \cite{byrnes2019}. The phase cancelling $C_s$ reaches \SI{120}{rad} at \SI{20}{mrad}. Adding \SI{-275}{nm} of defocus reduces it to a \SI{40}{rad} range and the power from \SI{10}{\micro W} to \SI{0.23}{\micro W}. Outside the aperture the phase slope falls linearly to zero over 0.8 aperture radii. The potential peaks at \SI{128}{mV} at the aperture edge, and sheet conduction carries \SI{0.6}{\percent} of the photocurrent. On an isolated membrane, the phase within the aperture deviates from the target by \SI{0.02}{rad} r.m.s.\ after refocusing. The power rises to \SI{32}{\micro W} for $\mu_p=\SI{0.1}{cm^2\,V^{-1}s^{-1}}$, and is \SI{0.03}{\micro W} and \SI{20}{\micro W} for \SIlist{15;25}{mrad} apertures. Radiative cooling keeps a \SI{2}{mm} membrane within \SI{5}{mK} at the \SI{0.12}{\micro W} absorbed, but \SI{0.23}{mW} ($J_0$ $10^3$ times larger) would heat it by \SI{5}{K}. The beam deposits about four electron--hole pairs per electron in the layer, $\sim\SI{11}{\percent}$ of the design photocurrent per nA, but more than the local photocurrent near the plate center above $\sim\SI{0.02}{nA}$. The stack scatters a third or more of the electrons inelastically ($t/\lambda_\text{in}\approx0.4$--0.6), and thickness variations add \SI{0.09}{rad} per nm of a-Si:H and \SI{0.2}{rad} per nm of Pt.